\documentclass[preprint,12pt]{elsarticle}

\usepackage[colorlinks,linkcolor=red,anchorcolor=blue,citecolor=blue]{hyperref}
\usepackage{colortbl}
\definecolor{mygray}{gray}{.7}

\usepackage{amssymb,amsmath,amsthm,amscd,latexsym}
\usepackage{color}
\usepackage{indentfirst}
\usepackage{amsmath}
\usepackage{threeparttable}
\usepackage{enumerate}
\usepackage{diagbox}
\usepackage{appendix}
\allowdisplaybreaks[4]

\renewcommand{\paragraph}{\roman{paragraph}}
\input cyracc.def

\newtheorem{theorem}{Theorem}
\newtheorem{lemma}{Lemma}

\newtheorem{definition}{Definition}
\newtheorem{remark}{Remark}
\newtheorem{example}{Example}

\begin{document}

\begin{frontmatter}

\title{The minimum distance of double circulant cubic residue codes\footnote{This work was supported by the National Natural Science Foundation of China (No. 62562055), the Key Project of Gansu Natural Science Foundation (Grant No. 23JRRA685) and the Funds for Innovative Fundamental Research Group Project of Gansu Province (Grant No. 23JRRA684).}}
\author[1,2]{Wanchu Ma}
\ead{2152502641@qq.com}

\author[1]{Cuiping Zhang \corref{cor1}}
\ead{zhangcp@nwnu.edu.cn}

\author[1,2,3]{Xiaoni Du }
\ead{duxn@nwnu.edu.cn}

\address[1]{College of Mathematics and Statistics, Northwest Normal University,\\
Lanzhou, Gansu 730070, P.R. China}
\address[2]{Key Laboratory of Cryptography and Data Analytics,\\
Northwest Normal University, Lanzhou, Gansu 730070, P.R. China}
\address[3]{Gansu Provincial Research Center for Basic Disciplines of Mathematics and Statistics,\\
Lanzhou, 730070, Gansu, China.}

\cortext[cor1]{Corresponding author}

\begin{abstract}
Double circulant codes have important applications in quantum error correction, cryptography, secure communication, and classical communication systems.
In this paper, we derive a tighter bound on the codeword weights, thereby improving upon the bound obtained by Shi et al. Furthermore, we derive an upper bound on the minimum distance of the binary double circulant cubic residue codes and present the equivalence of three classes of cubic residue cyclic
codes. We also obtain the matrix representation of the idempotents of these codes and propose a conjecture on the minimum distance using Magma.
\end{abstract}


\end{frontmatter}

\section{Introduction}
An $[n, k]$ linear code $C$ of length $n$ and dimension $k$ over $\mathbb{F}_q$ is a linear subspace of $\mathbb{F}_q^n$, where $q$ is a prime power. Any $k$ linearly independent vectors in $C$ form a $k \times n$ matrix $G$ called the generator matrix of the linear code $C$. For a codeword $\boldsymbol{c}=(c_1,c_2,\ldots,c_n)\in C$, its support is defined by $supp(\boldsymbol{c})=\{1\leq i\leq n\mid c_i\neq0\}$. Let $|S|$ denote the cardinality of a set $S$. The Hamming weight of $\boldsymbol{c}$ is $w(\boldsymbol{c})=|supp(\boldsymbol{c})|$, and the minimum Hamming distance of $C$ is $d=\min\limits_{\boldsymbol{c}\in C\setminus\{0\}}w(\boldsymbol{c})$.  An $[n, k]$ linear code is called an $[n, k, d]$ linear code over $\mathbb{F}_q$ with the
minimum Hamming weight $d$.
%


Linear codes play an important role in communication systems and data storage due to their error-correcting capability. In coding theory, it is of particular interest to study classes of linear codes possessing rich algebraic structures, since such structures often lead to efficient encoding and decoding algorithms.
Among these classes, cyclic codes constitute one of the most important families of linear codes. A cyclic code can be identified with an ideal of the quotient ring
$
\mathbb{F}_q[x]/(x^n-1),
$
which allows algebraic methods to be applied to the investigation of their structures and parameters.
In particular, double cyclic codes have attracted considerable attention since they preserve many useful algebraic properties while exhibiting more flexible structures.

Binary double circulant codes, as an important subclass of quasi-cyclic codes of index 2, have been widely studied from different perspectives \cite{5,6,7,8,9,10,11,12}.
Karlin \cite{14} studied the connection between binary double circulant codes and quadratic residues modulo a prime, and Beenker \cite{6} later further investigated this problem in his doctoral thesis. Subsequently, quadratic residue codes were generalized to higher-order residue codes \cite{16,17}. As a natural extension of quadratic residue codes, cubic residue codes exhibit richer algebraic and combinatorial structures.

More recently, Shi et al. \cite{shi} extended the work of Helleseth and Voloch \cite{7} on binary double circulant codes associated with quadratic residues to the case of double circulant codes associated with cubic residues. Furthermore, by using cyclotomic numbers and Weil's inequality for multiplicative character sums, they obtained bounds on the codeword weights of double circulant cubic residue codes and gave a related inequality for their minimum distance.



In this paper, we study binary double circulant cubic residue codes (see Subsection~2.1 for the definition).
First, through a more precise analysis of the special case where a given vector has weight $2$, we derive tighter bounds than those previously reported, which not only makes the estimates more precise, but also implies that the bounds obtained in the original work are trivial in some cases.
Second, by employing the theory of association schemes, we give a new and more concise proof of Theorem 2.5 of Shi et al. \cite{shi}.
Finally, we present an upper bound on the minimum distance of binary double circulant cubic residue codes, establish the equivalence of three classes of cubic residue cyclic codes, and obtain matrix representations of their idempotents. Based on several examples computed using Magma, we propose a conjecture on their minimum distances.


The organization of the rest of this paper is as follows. Section 2 introduces the necessary preliminaries on cyclic codes, double circulant $N$-th residue codes, cyclotomic numbers, and association schemes.
Section 3 reviews the results of Shi et al. and derives a tighter bound on the codeword weights, thereby improving upon their bound.
Section 4 establishes several auxiliary lemmas needed for the proofs of the main results and then presents the proofs. Finally, Section 5 concludes the paper.

\section{Preliminary}

In this section, we introduce the necessary preliminaries, including cyclic codes, double circulant $N$-th residue codes, cyclotomic numbers, and basic results on association schemes.

\subsection{Cyclic codes and double circulant cubic residue codes}

A linear code $C \subseteq \mathbb{F}_q^n$ is cyclic if
$(c_0,c_1,\ldots,c_{n-1}) \in C$ implies
$(c_{n-1},c_0,\ldots,c_{n-2}) \in C$.
By identifying $(c_0,c_1,\ldots,c_{n-1}) \in \mathbb{F}_q^n$ with
\[
c_0+c_1x+c_2x^2+\cdots+c_{n-1}x^{n-1}
\in \mathbb{F}_q[x]/\langle x^n-1\rangle,
\]
the corresponding cyclic code $C \subseteq \mathbb{F}_q^n$ is an ideal of
$\mathbb{F}_q[x]/\langle x^n-1\rangle$.
Since every ideal of $\mathbb{F}_q[x]/\langle x^n-1\rangle$ is principal,
there exists a monic polynomial $g(x)$ of the smallest degree such that
$C=\langle g(x)\rangle$, where $g(x)\mid x^n-1$.
The polynomial $g(x)$ is unique and is called the generator polynomial of $C$.

Let $p$ be an odd prime and $p-1=lN$, where $l$ and $N$ are positive integers greater than $1$, and let $\lambda$ be a primitive element of $\mathbb{F}_p$. Denote the subgroup of order $l$ of  $\mathbb{F}_p^{*}=\mathbb{F}_p\setminus \{0\}$ by $H=\langle \lambda^N\rangle$ and the cosets by $H_k=\lambda^{k-1}H$ for $1\leq k\leq N$. By convention, $H_0=\{0\}$. For any $\boldsymbol{x}=(x_0,x_1,\ldots,x_N)\in \mathbb{F}_q^{N+1}$, we define the $p\times p$ circulant matrix $A=(a_{ij})$ by setting $a_{ij}=x_k$ if and only if $j-i\in H_k$. Accordingly, the $q$-ary codes with generator matrix $$P=\begin{pmatrix}I_n&A\end{pmatrix}$$ is called double circulant $N$-th residue codes modulo $p$, denoted by $CP_p(\boldsymbol{x},q,N),$ where $I_n$ is the $n\times n$ identity matrix, and $A$ is a circulant $n\times n$ matrix.

In this paper, we focus on the $CP_p(\boldsymbol{x},q,N)$ in the case of $\boldsymbol{x}=(0,1,0,0)$, $N=3$, and $q=2$ unless otherwise stated. For simplicity, for some odd primes $p$, we write $CP$ instead of $CP_p(\boldsymbol{x},q,N)$.
We next recall an equivalent definition of the double circulant cubic residue code given by Shi et al. \cite{shi}.

\begin{definition}\cite{shi}\label{def3}
Let $C_p$ denote the double circulant cubic residue code, i.e.,
$$
C_p=\left\{c_a=(a(x),a(x)q(x))\mid a(x)\in \mathbb{F}_2[x]/(x^p-1)\right\},
$$
and view $\mathbb{F}_2^{2p}$ as $\mathbb{F}_2[x]/(x^p-1)\bigoplus \mathbb{F}_2[x]/(x^p-1)$, where $\mathbb{F}_p^*=\langle\lambda\rangle$, $q(x)=\sum\limits_{i\in H_1}x^i$, $H_1=\langle\lambda^3\rangle$, and $p$ is an odd prime with $p\equiv 1\pmod{3}$.

\end{definition}

\subsection{Cyclotomy and cyclotomic association schemes}

A prime $p$, a positive integer $N$ and the cosets $H_k~(1\leq k\leq N)$ are defined as above.
For arbitrary integers $i,j$ satisfying $0\leq i,j\leq N-1$, an $N$-cyclotomic number is defined as
$$
(i,j)_N=\left|(H_{i+1}+1) \cap H_{j+1}\right|.
$$
Denote the $N$-cyclotomic matrix by $M_N=(m_{ij})$, where $m_{ij}=(i,j)_N$.

The lemma below presents the results on the 3-cyclotomic number modulo prime $p$, and the restrictions on the parameters of $p,s,t,a,b,c$ throughout the paper always satisfy the conditions stated in Lemma \ref{cyclotomic numbers}.

\begin{lemma}\cite[Theorem 2.3.1, P.74]{berndt}\label{cyclotomic numbers}
Let $p$ be an odd prime, $s\equiv 1 \pmod 3$ and $t$ be an integer with $4p=s^2+27t^2$. Then the cubic cyclotomic matrix $M_3$ has the form
$$
\begin{pmatrix}
a&b&c\\
b&c&a+1\\
c&a+1&b
\end{pmatrix},
$$
where $a,b,c$ satisfy the linear relations
\begin{equation}\label{eq1}
\begin{cases}
 9a=p-8+s,\\
 18b=2p-4-s-9t,\\
 18c=2p-4-s+9t.
 \end{cases}
\end{equation}

\end{lemma}
Below, we present the concept of association scheme.

\begin{definition}\label{jhfa}\cite{jhfa}
Let $m$, $n$ be positive integers. Let $X$ be a nonempty set of cardinality $n$ and let $R_0,R_1,\ldots,R_m$ be subsets of $X \times X$ that satisfy the following conditions.

\begin{itemize}
  \item[$(i)$]$R_0 = \{(x,x)\mid x \in X\}$;
  \item[$(ii)$] $X \times X = R_0 \cup R_1 \cup\cdots\cup R_m,~
  R_i \cap R_j =\emptyset~(i\neq j)$;
  \item[$(iii)$] For each $i \in\{0, 1,\ldots, m\}$, there exists some
  $i^\prime\in \{0, 1,\ldots, m\}$ such that
  $^tR_i=R_{i^\prime}$, where
  $^tR_i=\{(x, y)\mid (y, x) \in R_i\}$;
  \item[$(iv)$] For any $i, j, k \in\{0, 1,\ldots, m\}$, the number
  \[
  p_{ij}^k=
  \left|\{z\in X\mid (x, z)\in R_i, (z, y)\in R_j\}\right|
  \]
  is constant whenever $(x, y)\in R_k$.
\end{itemize}
Such a configuration $\mathfrak{X} =(X, \{R_i\}_{0\leq i\leq m})$ is called an association scheme of class $m$ on $X$. The numbers $p_{ij}^k$ are called the intersection numbers of $\mathfrak{X}$.

The association scheme $\mathfrak{X}$ is said to be commutative if
\begin{itemize}
  \item[$(v)$] $p^k_{ij} = p^k_{ji}$ for all
  $i,j,k\in\{0, 1,\ldots, m\}$.
\end{itemize}

Further, $\mathfrak{X}$ is said to be symmetric if
\begin{itemize}
  \item[$(vi)$] $i^\prime = i$ for all
  $i\in\{0,1,\ldots,m\}$.
\end{itemize}
\end{definition}

The adjacency matrix $A_i$ of $R_i$ is the matrix of degree $n$ whose rows and
columns are indexed by the elements of $X$ and whose $(x, y)$ entry is given by
$$
(A_i)_{xy}=
\begin{cases}
1,&(x,y)\in R_i,\\
0,&\text{otherwise}.
\end{cases}
$$

Conditions $(i)$-$(vi)$ in the definition of an association scheme are equivalent to the following $(i^\prime)$-$(vi^\prime)$, respectively.
\begin{itemize}
  \item [$(i^\prime)$]$A_0 = I_n$, the identity matrix;
  \item [$(ii^\prime)$]$A_0 + A_1 + \cdots+ A_m = J$, the all-one matrix;
  \item [$(iii^\prime)$]$^tA_i = A_{i^\prime}$;
  \item [$(iv^\prime)$]$A_iA_j = \sum\limits_{k=0}^m p^k_{ij}A_k,~i, j\in\{0, 1,\ldots, m\}$;
  \item [$(v^\prime)$]$A_iA_j = A_jA_i,~i,j\in\{0, 1,\ldots, m\}$;
  \item [$(vi^\prime)$]$^tA_i = A_i,~i\in\{0, 1,\ldots, m\}$.
\end{itemize}

Let $k_i = p^0_{ii^\prime}$. Then $k_i$, called the valency of the relation $R_i$, denotes the number of elements $y \in X$ satisfying $(x,y) \in R_i$ for each fixed $x \in X$, where $i\in\{0, 1,\ldots, m\}$. Clearly,
\begin{align*}
k_0 =1,~k_i = k_{i^\prime},~|X| = k_0 + k_1 + \cdots + k_m.
\end{align*}

Let $\delta$ be the Kronecker delta: $\delta_{ii} =1$ and $\delta_{ij} =0$ for $i \neq j$. Then the value of $p^k_{ij}$ satisfies the following lemma.

\begin{lemma}\cite{jhfa}\label{lem2} Let the symbols be defined as above. Then the following holds.

\begin{itemize}
  \item [$(i)$]$p_{0j}^k=\delta_{jk}$, $p_{i0}^k=\delta_{ik}$;
  \item [$(ii)$]$p_{ij}^0=k_i\delta_{ij^\prime}$;
  \item [$(iii)$]$\sum\limits_{j=0}^m p_{ij}^k=k_i$;
  \item [$(iv)$]$k_\gamma p_{\alpha\beta}^\gamma=k_\beta p_{\alpha^\prime \gamma}^\beta=k_\alpha p_{\gamma\beta^\prime}^\alpha$, where $\alpha,\beta,\gamma\in\{0, 1,\ldots, m\}$.
\end{itemize}
\end{lemma}

We conclude this subsection by taking $X=\mathbb{F}_p$ in Definition \ref{jhfa} to introduce the result on $N$-cyclotomic number.
Define $X=\mathbb{F}_p$ and $$R_i=\{(x,y)\in X\times X \mid y-x\in H_i\}$$ for $0\leq i\leq N$. Then $(\mathbb{F}_p,\{R_i\}_{0\leq i\leq N})$ is
a commutative association scheme, and which is called the $N$-cyclotomic association scheme.
Notice that $-1 = \lambda^{\frac{q-1}{2}} = \lambda^{\frac{rN}{2}}$. So we have $-1=\left(\lambda^N\right)^{\frac{r}{2}} \in H_1$ if $r$ is even, and $-1=\lambda^{\frac{N}{2}}\left(\lambda^N\right)^{\frac{r-1}{2}} \in H_{\frac{N}{2}+1}$, otherwise.
Therefore, $(\mathbb{F}_p,\{R_i\}_{0\leq i\leq N})$ is
a symmetric association scheme if and only if $r$ is even.

It is clear that $\left(0,\lambda^{k-1}\right) \in R_k$, $k=1,2,\ldots,N$, and it follows from the definitions that
\begin{equation*}
\begin{aligned}
p_{ij}^k &= \left| \left(-H_j+\lambda^{k-1}\right) \cap H_i\right| \\
&= \left| \left(-\lambda^{1-k}H_j+1\right) \cap \lambda^{1-k}H_i \right|,
\end{aligned}
\end{equation*}
for $i,j\in\{0,1,\ldots,N\}$ and $p_{ij}^k=0$ for $i=0$ or $j=0$.
And so, for any $k\in\{0,1,\ldots,N\}$ and any nonzero $i,j$, we have
\begin{equation}\label{eq2.3}
\begin{aligned}
p_{ij}^k &= \left| \left(-H_{j-k+1}+1\right) \cap H_{i-k+1} \right| \\
&=
\begin{cases}
\left| \left(H_{j-k+1}+1\right) \cap H_{i-k+1} \right|, &  r \text{ is even}, \\
\left| \left(H_{j+\frac{N}{2}-k+1} + 1\right) \cap H_{i-k+1} \right|, & r \text{ is odd},
\end{cases} \\
&=
\begin{cases}
(j-k, i-k)_N, &  r \text{ is even}, \\
\left(j+ \frac{N}{2}-k, i-k\right)_N, &  r \text{ is odd},
\end{cases}
\end{aligned}
\end{equation}
where $(i, j)_N$ denotes a cyclotomic number, $1\leq i, j\le N-1$, and the variable $v$ in subset of $H_{v+1}$ are modulo $N$.

\subsection{Character sum}
Let $g$ be a fixed primitive element of $\mathbb{F}_q$ with $q$ being a prime power. For each $j=0,1,\ldots,q-2$, the function $\psi_j$ with
$$
\psi_j(g^k)=e^{2\pi i jk/(q-1)} ~~\mathrm{for}~k=0,1,\ldots,q-2,~ i=\sqrt{-1}
$$
defines a multiplicative character of $\mathbb{F}_q$, and every multiplicative character $\psi$ of $\mathbb{F}_q$ is obtained in this way.

Based on the definition of the multiplicative character $\psi$, we have the following basic facts on polynomial, which is essential to the proof of the inequality.


\begin{lemma}\cite{3}(Weil-bound)\label{lem:weil-bound}
Let $\psi$ be a multiplicative character of $\mathbb{F}_q$ of order $m > 1$, where $q$ is a prime power, and let $f(x)\in \mathbb{F}_q[x]$ be a monic polynomial of positive degree that is not an $m$-th power of a polynomial. Suppose that $e$ is the number of distinct roots of $f(x)$ in its splitting field over $\mathbb{F}_q$. Then for every $a \in \mathbb{F}_q$, we have
$$
\big|\sum_{x \in \mathbb{F}_q}\psi(af(x))\big|\leq (e-1)\sqrt{q}.
$$
\end{lemma}


\begin{definition}\label{def2}
Let $p$ be an odd prime with $p\equiv 1\pmod{3}$,  $\mathbb{F}_p^* = \langle \lambda\rangle$ and $H_i=\lambda^{i-1}\langle \lambda^3\rangle$ for  $1\leq i\leq 3$. Denote $\omega=e^{\frac{2\pi i}{3}}\in \mathbb{C}$ by a primitive cubic root of unity, where $\mathbb{C}$ is the field of complex numbers. The multiplicative character $\psi$ of $\mathbb{F}_p$ is defined as
$$\psi(0)=0,~\psi(c)=\omega^{i-1},~c\in H_i.$$
\end{definition}

We can further construct the function  $\zeta(c)=1-2\left(\frac{\psi(c)^0+\psi(c)+\psi(c)^2}{3}\right)$, where $0^0=1$,
which in turn provides a key tool for the calculation of the codeword weight. Obviously, we have
\begin{equation}\label{eq4}
\zeta(c)=
\begin{cases}
\dfrac{1}{3},&c=0,\\
-1,&c\in H_1,\\
1,&c\in H_2\cup H_3.
\end{cases}
\end{equation}

\section{Bounds on the codeword weights and minimum distance}
For comparison with our main results in the second subsection, we first review the results of Shi et al. on the codeword weights of double circulant cubic residue codes. We then establish tighter bounds on the codeword weights. The proofs are given in Subsection \ref{subsection 4.1}. Finally, we present an upper bound on the minimum distance of binary double circulant cubic residue codes and present the equivalence of three classes of cubic residue cyclic codes.


\subsection{The results of Shi et al. on the codeword weights}\label{subsection 3.1}



%
In this subsection, we begin by introducing the necessary notation, then review the main results of Shi et al. on the codeword weights of double circulant cubic residue codes.

For a polynomial $a(x)=\sum\limits_{j=0}^{p-1}a_jx^j$ with weight $r$ in Definition \ref{def3}, we denote the support of $a(x)$ by \begin{equation}\label{eq:J}
J_{\alpha}=\{j\mid a_j=1,~0\leq j\leq p-1\},
\end{equation}
which implies $|J_\alpha|=r$. To simplify, set
\begin{equation}\label{u0,Z}
u_0=\sqrt{p}\big((4r-5)5^{r-1}+1\big)~\text{and}~ \mathbf{Z}(x-J_\alpha)=\prod_{j\in J_\alpha}\zeta(x-j)
\end{equation}
for any $x\in\mathbb{F}_p$, where $x-j$ is taken modulo $p$ and $\zeta$ is defined as in Eq.\eqref{eq4}.


To prove the weight $w(c_a)$ of Theorem \ref{thm1} in \cite{shi}, the following Lemmas \ref{lem4'}-\ref{lem5} are presented.

\begin{lemma}\cite{shi}\label{lem4'}
Let $p$ be an odd prime with $p\equiv 1\pmod{3}$, and $\mathbb{F}_p^* = \langle \lambda\rangle$. Let $H_i=\lambda^{i-1}\langle \lambda^3\rangle$ for $1\leq i\leq 3$, $J_\alpha$ and $\mathbf{Z}(x-J_\alpha)$ be defined as in Eqs.\eqref{eq:J} and \eqref{u0,Z}, respectively.
For the codeword $c_a$ defined in Definition \ref{def3}, its weight $w(c_a)$ is given by
\begin{align*}
w(c_a)=\left|J_\alpha\right|+\frac{1}{2}\Big(p-\big(3\sum\limits_{x\in J_\alpha}\mathbf{Z}(x-J_\alpha)+\sum\limits_{x\in \mathbb{F}_p}\mathbf{Z}(x-J_\alpha)\big)\Big).
\end{align*}
\end{lemma}

\begin{lemma}\cite{shi}\label{lem5}
Let the symbols be defined as above.
Then
\begin{align*}
|\sum\limits_{x\in \mathbb{F}_p}\mathbf{Z}(x-J_\alpha)|\leq\frac{1}{3^r}(1+u_0).
\end{align*}
\end{lemma}

\begin{theorem}\cite{shi}\label{thm1}
Let the symbols be defined as above.
Then the weight $w(c_a)$ of codeword $c_a$  satisfies
\begin{align*}
\frac{1}{2}\left(p+3r-\frac{1+u_0}{3^r}\right)\leq w(c_a)\leq \frac{1}{2}\left(p+3r-\frac{1-u_0}{3^r} \right).
\end{align*}
\end{theorem}


\begin{remark}
It is worth noting that Lemmas \ref{lem4'} and \ref{lem5} contain errors, which in turn lead to an error in Theorem \ref{thm1}. These issues will be corrected in Subsection~3.2.
\end{remark}


\subsection{Improved bounds on the codeword weights}

In this subsection, we first correct the errors of the results discussed above. Specifically, Lemma \ref{lem4} and Eq.\eqref{lem7-1} in Lemma \ref{lem:sum} provide corrected versions of Lemma \ref{lem4'} and Lemma \ref{lem5}, respectively, while Eq.\eqref{lem7-2} in Lemma \ref{lem:sum} provides a corrected versions of Theorem \ref{thm1}. We then establish bounds tighter on the codeword weights than those in Theorem \ref{thm1}.

From the perspective of association schemes, we provide an equivalent definition of the code $C_p$ in Definition 1 and denote it by $CP$ throughout the rest of this paper. Let the vector $\alpha=(a_0,a_1,\ldots,a_{p-1})$ correspond to the polynomial $a(x)=\sum\limits_{j=0}^{p-1}a_jx^j \in \mathbb{F}_2[x]/(x^p-1)$ introduced in Subsection \ref{subsection 3.1}. We define
\begin{equation}\label{eq:CP}
CP=\left\{c_{\alpha}=(\alpha,\alpha A_1)\mid \alpha\in \mathbb{F}_2^{p}\right\},
\end{equation}
where $A_1$ denotes the adjacency
matrix of the cubic cyclotomic association scheme.

We now present two lemmas on the minimum weight of the code $CP$, which are corrected versions of Lemma \ref{lem4'} and of Lemma \ref{lem5} together with Theorem \ref{thm1}.

\begin{lemma}\label{lem4} Let $p$ be an odd prime with $p\equiv 1\pmod{3}$, and let $J_{\alpha}$ and $\mathbf{Z}(x-J_\alpha)$ be defined as in Eqs.\eqref{eq:J} and \eqref{u0,Z}, respectively.
Then the weight $w(c_\alpha)$ of the codeword $c_\alpha$ in $CP$ is given by
\begin{align*}
w(c_\alpha)=\left|J_{\alpha}\right|+\frac{1}{2}\Big(p-\big(2\sum\limits_{x\in J_{\alpha}}\mathbf{Z}(x-J_{\alpha})+\sum\limits_{x\in \mathbb{F}_p}\mathbf{Z}(x-J_{\alpha})\big)\Big).
\end{align*}
\end{lemma}
\begin{proof}
Obviously, $$w(c_{\alpha})=w(\alpha)+w(\alpha A_1).$$
For any $x\in \mathbb{F}_p$, the $x$-th component of $\alpha A_1$, denoted by $(\alpha A_1)_x$,  such that
$(\alpha A_1)_x=1$
if and only if
$$n_x=\left|\{j\in J_{\alpha}~\vline~x-j\in H_1\}\right|$$
is odd, which is equivalent to
$$\mathbf{Z}(x-J_{\alpha})=\left\{\begin{array}{ll}-\frac{1}{3},&x\in J_{\alpha},
\cr
-1,&x\not\in J_{\alpha},
\end{array}\right.$$
according to Eq.(\ref{eq4}) and  the fact that
$$\mathbf{Z}(x-J_{\alpha})=\left\{\begin{array}{ll}\frac{(-1)^{n_x}}{3},&x\in J_{\alpha},
\cr
(-1)^{n_x},&x\not\in J_{\alpha}.\end{array}\right.$$
Therefore, we have
$$w(\alpha A_1)=|\{x\in J_{\alpha}\mid\mathbf{Z}(x-J_{\alpha})=-\frac{1}{3}\}|+\left|\{x\not\in J_{\alpha}\mid\mathbf{Z}(x-J_{\alpha})=-1\}\right|.$$
Moreover, since $\mathbf{Z}(x-J_{\alpha})=-\frac{1}{3}$ or $\frac{1}{3}$ for any $x\in J_{\alpha}$, we have
$$|\{x\in J_{\alpha}\mid\mathbf{Z}(x-J_{\alpha})=-\frac{1}{3}\}|=\frac{1}{2}\big(r-3\sum\limits_{x\in J_{\alpha}}\mathbf{Z}(x-J_{\alpha})\big),$$
where $r=w(\alpha)=\left|J_{\alpha}\right|$.
Similarly, since $\mathbf{Z}(x-J_{\alpha})=-1$ or $1$ for any $x\not\in J_{\alpha}$, we have
$$|\{x\not\in J_{\alpha}\mid\mathbf{Z}(x-J_{\alpha})=-1\}|=\frac{1}{2}\big(p-r-\sum\limits_{x\not\in J_{\alpha}}\mathbf{Z}(x-J_{\alpha})\big).$$
This completes the proof.
\end{proof}

\begin{lemma}\label{lem:sum} Let the symbols be defined as above, and let $u_0$ be defined as in Eq.\eqref{u0,Z}.
Then
\begin{equation}\label{lem7-1}
\frac{1}{3^r}(p-u_0)\leq\sum\limits_{x\in \mathbb{F}_p}\mathbf{Z}(x-J_{\alpha})\leq\frac{1}{3^r}(p+u_0),
\end{equation}
and the weight $w(c_{\alpha})$ is bounded
by
\begin{align}\label{lem7-2}
\frac{1}{2}\left(p+\frac{4r}{3}-\frac{p+u_0}{3^r}\right)\leq w(c_\alpha)\leq \frac{1}{2}\left(p+\frac{8r}{3}-\frac{p-u_0}{3^r}\right).
\end{align}
\end{lemma}
\begin{proof}
Denote by $Z_3=\{0,1,2\}$, $\beta=(s_1,s_2,\ldots,s_r)\in Z_3^{r}$, $e=w(\beta)$, and $D_{\beta}=(-2)^e$.

Then by the definition of $\zeta(c)$,
we have
$$\begin{array}{ll}\mathbf{Z}(x-J_{\alpha})&=\prod\limits_{j\in J_{\alpha}}\zeta(x-j)\cr
&=\prod\limits_{j\in J_{\alpha}}\frac{1-2\psi(x-j)-2\psi(x-j)^2}{3}\cr
&=\frac{1}{3^r}\prod\limits_{j\in J_{\alpha}}\big(1-2\psi(x-j)-2\psi(x-j)^2\big)\cr
&=\frac{1}{3^r}\sum\limits_{\beta\in Z_3^{r}}D_{\beta}\prod\limits_{i=1}^{r}\psi(x-j_i)^{s_i}\cr
&=\frac{1}{3^r}\sum\limits_{\beta\in Z_3^{r}}D_{\beta}\psi\big(\prod\limits_{i=1}^{r}(x-j_i)^{s_i}\big).\cr
\end{array}$$
If we set $f_{\beta}(x)=\prod\limits_{i=1}^{r}(x-j_i)^{s_i}$, then
\begin{equation}\label{eq}
\begin{aligned}
\sum\limits_{x\in \mathbb{F}_p}\mathbf{Z}(x-J_{\alpha})
&=\frac{1}{3^r}\sum\limits_{\beta\in Z_3^{r}}D_{\beta}\sum\limits_{x\in \mathbb{F}_p}\psi(f_{\beta}(x))\cr
&=\frac{1}{3^r}\big(p+\sum\limits_{0\not=\beta\in Z_3^{r}}D_{\beta}\sum\limits_{x\in \mathbb{F}_p}\psi(f_{\beta}(x))\big).
\end{aligned}
\end{equation}
By Lemma \ref{lem:weil-bound}, we have
$$
\frac{1}{3^r}(p-u_0)\leq\sum\limits_{x\in \mathbb{F}_p}\mathbf{Z}(x-J_{\alpha})\leq\frac{1}{3^r}(p+u_0).
$$

On the other hand, from the definition of $r$, it is clear that
\begin{align*}
-r\leq 3\sum_{x\in J_{\alpha}}\mathbf{Z}(x-J_{\alpha})\leq r,
\end{align*}
that is,
\begin{equation}\label{neq1}
-\frac{2r}{3}\leq 2\sum\limits_{x\in J_{\alpha}}\mathbf{Z}(x-J_{\alpha})\leq \frac{2r}{3}.
\end{equation}
Altogether, we obtain
\begin{align*}
\frac{1}{2}\left(p+\frac{4r}{3}-\frac{p+u_0}{3^r}\right)\leq w(c_\alpha)\leq \frac{1}{2}\left(p+\frac{8r}{3}-\frac{p-u_0}{3^r}\right).
\end{align*}
This completes the proof.
\end{proof}

Below, we present tighter bounds on the codeword weights. To this end, we first introduce the following notation:
$$u_1=\sqrt{p}\sum_{e=3}^r\binom{r}{e}4^e(e-1)=u_0-8\sqrt{p}r(r-1),$$
$$u_2=\sum_{e=3}^r\binom{r}{e}4^e\rho_e,~u_3=4\sum\limits_{\substack{u,v\in J_{\alpha}\\u<v}}h_{uv},$$
where $\rho_e=\lfloor(e-1)\sqrt{p}\rfloor$, $\lfloor \cdot \rfloor$ denotes the floor function, and $h_{uv}=\sum\limits_{i,j = 1}^2 \sum\limits_{x\in \mathbb{F}_p} \psi((x-u)^i (x- v)^j)$ for any distinct $u,v\in\mathbb{F}_p$. Clearly, $u_2\le u_1$.

\begin{theorem}\label{result:thm1}
Let $p$ be an odd prime with $p\equiv 1\pmod{3}$, and let $J_{\alpha}$ and $CP$ be defined as in Eqs.\eqref{eq:J} and \eqref{eq:CP}, respectively.
Then the weight $w(c_{\alpha})$ of any codeword $c_{\alpha}\in CP$ satisfies
\begin{align}\label{u1}
\frac{1}{2}\left( p+\frac{4r}{3}-\frac{p+u_3+u_1}{3^r}\right)\leq w(c_{\alpha})\leq \frac{1}{2}\left(p+\frac{8r}{3}-\frac{p+u_3-u_1}{3^r}\right).
\end{align}
\end{theorem}

In particular, replacing $u_1$ by $u_2$ in Theorem \ref{result:thm1} gives a tighter bound for $c_{\alpha}$, that is,
\begin{align}\label{u2} \frac{1}{2}\left(p+\frac{4r}{3}-\frac{p+u_3+u_2}{3^r}\right)\leq w(c_{\alpha})\leq
\frac{1}{2}\left(p+\frac{8r}{3}-\frac{p+u_3-u_2}{3^r}\right).
\end{align}

\begin{proof}
Please see Subsection \ref{subsection 4.1} for the proof.
\end{proof}




By analyzing the possible values of $u_3$, we obtain the following theorem.

\begin{theorem}\label{result:thm3}
Let $p$ be an odd prime such that $p\equiv 1\pmod{3}$, and let $4p = {s}^2 + 27{t}^2$ with $s\equiv 1\pmod 3$.
Let $J_{\alpha}$ and $CP$ be defined as in Eqs.\eqref{eq:J} and \eqref{eq:CP}, respectively. Set $r_1=2r(r-1)(s-2)$, $r_2=r(r-1)(s+9t+4)$ and $r_3=r(r-1)(s-9t+4)$. Then, for every codeword $c_{\alpha}\in CP$, its Hamming weight satisfies the following bounds.
\begin{itemize}
      \item [$(i)$] If $s\geq 3t$, then
$$\frac{1}{2}\left(p+\frac{4r}{3}-\frac{p+r_1+u_2}{3^r}\right)\leq w(c_{\alpha})\leq
\frac{1}{2}\left(p+\frac{8r}{3}-\frac{p-r_2-u_2}{3^r}\right).
$$
      \item [$(ii)$] If $s\leq -3t$, then
$$\frac{1}{2}\left(p+\frac{4r}{3}-\frac{p-r_3+u_2}{3^r}\right)\leq w(c_{\alpha})\leq
\frac{1}{2}\left(p+\frac{8r}{3}-\frac{p+r_1-u_2}{3^r}\right).
$$
      \item [$(iii)$] If $-3t<s<3t$, then
$$\frac{1}{2}\left(p+\frac{4r}{3}-\frac{p-r_3+u_2}{3^r}\right)\leq w(c_{\alpha})\leq
\frac{1}{2}\left(p+\frac{8r}{3}-\frac{p-r_2-u_2}{3^r}\right).
$$
\end{itemize}

\end{theorem}

\begin{proof}
Please see Subsection \ref{subsection 4.1} for the proof.
\end{proof}

\begin{remark}
\begin{itemize}
  \item [$(1)$]Theorem \ref{result:thm3} establishes a strictly tighter bound on the code weight compared to Theorem \ref{thm1}.
  \item [$(2)$]For the convenience of the reader, Theorems \ref{result:thm1} and \ref{result:thm3} are presented as progressively refined results. Theorem \ref{result:thm1} establishes a tighter bound through a more precise analysis of the special case in which a given vector has weight $2$ (corresponding to $u_3$). Theorem \ref{result:thm3} further refines the bound given in Eq.\eqref{u2} by taking into account three specific values of $u_3$.


\end{itemize}
\end{remark}

The following example obtained from Magma program are presented to illustrate the validity of Eq.\eqref{u2}.

\begin{example}
$(1)$ If $p=13$, then $s=-5$, $t=1$, and $s<-3t$. Therefore,
\small
$$
\frac{1}{2}\left(13+\frac{4r}{3}-\frac{13+10r(r-1)+u_2}{3^r}\right)
\leq w(c_{\alpha})
\leq
\frac{1}{2}\left(13+\frac{8r}{3}-\frac{13-14r(r-1)-u_2}{3^r}\right).
$$
\normalsize
It follows that $6\leq w(c_{\alpha})\leq 10$ when $r=2$, and $0\leq w(c_{\alpha})\leq 20$ when $r=3$.

$(2)$ If $p=19$, then $s=7, t=1$, and $s>3t$. Therefore,
\small
$$\frac{1}{2}\left(19+\frac{4r}{3}-\frac{19+10r(r-1)+u_2}{3^r}\right)\leq w(c_{\alpha})\leq
\frac{1}{2}\left(19+\frac{8r}{3}-\frac{19-20r(r-1)-u_2}{3^r}\right).
$$
\normalsize
It follows that $9\leq w(c_{\alpha})\leq 13$ when $r=2$, and $1\leq w(c_{\alpha})\leq 24$ when $r=3$.
\end{example}

%


\subsection[The minimum distance of the code CP]
{The minimum distance of the code $CP$}
In this subsection, we present an upper bound on the minimum distance of binary double circulant cubic residue codes.

\begin{theorem}\label{thm6}
Let the symbols be defined as above, and let $C_i$ denote the cyclic code generated by the row vectors of $A_i$, for $i=1,2,3$. Then the following statements hold.

\begin{itemize}
  \item [$(i)$]$C_1, C_2$ and $C_3$ are mutually equivalent.
  \item [$(ii)$]If $s$ and $t$ are even, the matrices $A_i$ serve as pairwise orthogonal idempotents corresponding to $C_i$. Furthermore, the minimum distances of $CP,~C_i,~C_i^{\perp}$, denoted by $d(CP),~d(C_i)~\text{and}~ d(C_i^{\perp})$, respectively, satisfy the following inequality
$$d(CP)\leq d(C_i^{\perp})\leq d(C_i)\leq \frac{p-1}{3}.$$

  \item [$(iii)$]If $s$ and $t$ are odd, then the minimum distances of $CP$ and $C_1$ satisfy the following inequality
$$d(C_1)\leq\frac{p-1}{3},~d(CP)\leq \frac{p+2}{3}.$$
\end{itemize}
\end{theorem}

\begin{proof}
Please see Subsection \ref{subsection 4.2} for the proof.
\end{proof}

\begin{remark}
It is clear that Theorem \ref{thm6} provides an upper bound on the minimum distance of $CP$. Moreover, it establishes the equivalence among the three classes of cyclic codes and reveals the relationship between their minimum distances and those of their dual codes.
\end{remark}

The following example obtained from Magma program are presented to illustrate the validity of Theorem \ref{thm6}.

\begin{example}\label{Ex:d}
$(1)$ When $p = 7$, we have $s=t=1$, $a=b=0$, $c=1$, and the parameters of $CP$ is $[14, 7, 3]$. It is obvious that $d(CP)=3\leq\frac{7+2}{3}=3$.

$(2)$ When $p=13$, we have $s=-5$, $t=1$, $a=0$, $b=1$, $c=2$, and the parameters of $CP$ is $[26, 13, 5]$. It is obvious that $d(CP)=5\leq\frac{13+2}{3}=5$.

$(3)$ When $p=19$, we have $s=7$, $t=1$, $a=2$, $b=1$, $c=2$, and
the parameters of $CP$ is $[38, 19, 7]$. It is obvious that $d(CP)=7\leq\frac{19+2}{3}=7$.

$(4)$ When $p=31$, we have $s=4$, $t=2$, $a=3$, $b=2$, $c=4$, and
the parameters of $CP$ is $[62, 31, 5]$. It is obvious that $d(CP)=5\leq\frac{31-1}{3}=10$.

$(5)$ When $p=43$, we have $s=-8$, $t=2$, $a=3$, $b=4$, $c=6$, and the parameters of $CP$ is $[86, 43, 6]$. It is obvious that $d(CP)=6\leq\frac{43-1}{3}=14$.

These results are consistent with the result of Theorem \ref{thm6}.

\end{example}

%

\section{Proofs of the Theorems}
In this section, we provide proofs of the main theorems stated in the previous section.
\subsection{Proofs of the bound for the weight of codeword}\label{subsection 4.1}
We begin this subsection with the proof of Lemma \ref{lem9}, a more precise determination of $\sum\limits_{\substack{\beta\in Z_3^r \\ w(\beta)=2}} \sum\limits_{x\in \mathbb{F}_p} \psi(f_\beta(x))$ in Eq.\eqref{eq} in the proof of Lemma \ref{lem:sum}, which plays a crucial role in deriving tighter bounds on the codeword weights.

\begin{lemma}\label{lem9}
Let $\psi$ and $H_i~(1\leq i\leq 3)$ be defined in Definition \ref{def2}. If $u$ and $v$ are two distinct elements in $\mathbb{F}_p$, and
$f_{ij}(x) = (x-u)^i (x- v)^j$ for $1 \leq i,j \leq 2,$
then
$$
h_{uv}=\sum_{i,j = 1}^2 \sum_{x\in \mathbb{F}_p} \psi(f_{ij}(x)) =
\begin{cases}
-2 +s, & v-u \in H_1, \\
-2 + \frac{-s - 9t}{2}, & v-u \in H_2, \\
-2 + \frac{-s + 9t}{2}, & v-u \in H_3,
\end{cases}
$$
where $s,\,t$ satisfy
$4p = {s}^2 + 27{t}^2$ and $s\equiv 1\pmod 3.$
\end{lemma}

\begin{proof}
It is easy to obtain that
\begin{align*}
h_{uv} &= \sum_{i,j = 1}^2 \sum_{x\in \mathbb{F}_p} \psi(f_{ij}(x)) \\
&= \sum_{x\in \mathbb{F}_p} \psi((x-u)(x-v)) + \sum_{x\in \mathbb{F}_p} \psi((x-u)(x-v)^2) \\
&~~~~+ \sum_{x\in \mathbb{F}_p} \psi((x-u)^2(x-v)) + \sum_{x\in \mathbb{F}_p}\psi((x-u)^2(x-v)^2) \\
&= \sum_{\substack{x\in \mathbb{F}_p \\ x\neq u,v}} \left( \psi(x-u) + \psi(x-u)^2 \right) \left( \psi(x-v) + \psi(x- v)^2 \right).
\end{align*}
Note that for any $x \in \mathbb{F}_p^\ast$,
$$
\psi(x) + \psi(x)^2 =
\begin{cases}
2, & x \in H_1, \\
-1, & x \in H_2 \cup H_3.
\end{cases}
$$
We now compute $h_{uv}$ by considering the following four cases separately, where the proofs depend on Lemma \ref{cyclotomic numbers}.

\begin{itemize}
  \item [$(i)$] Suppose that $x-u\in H_1$ and $x-v\in H_1$. In this case, $x\in (H_1+u) \cap (H_1+v)$, and the number of such elements $x$  is given by
\begin{align} \label{r2}
|(H_1+u) \cap (H_1+v)| =
\begin{cases}
a, & v-u \in H_1, \\
b, & v-u\in H_2, \\
c, & v-u \in H_3,
\end{cases}
\end{align}
where $a,b,c$ are the cubic cyclotomic numbers defined in Lemma \ref{cyclotomic numbers}.  
It follows that
$$
(\psi(x-u) + \psi(x-u)^2) \big( \psi(x-v) + \psi(x-v)^2 \big) = 4.
$$
  \item [$(ii)$]  Suppose $x-u\in H_1$ and $x-v\in H_2 \cup H_3$. In this case, $x\in (H_1+u) \cap (H_2 \cup H_3+v)$, and the number of such elements $x$ is given by
$$
|(H_1+u) \cap (H_2\cup H_3+v)| =
\begin{cases}
b+c, & v-u \in H_1, \\
a+c+1, & v-u \in H_2, \\
a+b+1, & v-u \in H_3.
\end{cases}
$$
It follows that
$$
(\psi(x-u) + \psi(x-u)^2 )\big( \psi(x-v) + \psi(x-v)^2 \big)=-2.
$$
\end{itemize}

The cases $(iii)$ $x-u\in H_2\cup H_3$, $x-v\in H_1$ and $(iv)$ $x-u,x-v\in H_2\cup H_3$ are similar, and the proofs are therefore omitted.

Combining the above cases, the desired result follows directly. This completes the proof.
\end{proof}

We next give the proofs of Theorems \ref{result:thm1} and \ref{result:thm3}.

\textbf{Proof of Theorem \ref{result:thm1}.}
By Lemma \ref{lem:sum}, we have
$$\sum\limits_{x\in \mathbb{F}_p}\mathbf{Z}(x-J_{\alpha})=\frac{1}{3^r}\big(p+\sum\limits_{0\not=\beta\in Z_3^{r}}D_{\beta}\sum\limits_{x\in \mathbb{F}_p}\psi(f_{\beta}(x))\big).$$
Observe that
$\sum\limits_{x\in \mathbb{F}_p}\psi(x-j_i)^{s_i}=0$
when $e=1$. The value of $h_{uv}$ for $e=2$ is determined in Lemma \ref{lem9}. For $3\leq e\leq r$,
applying the Weil-bound in Lemma \ref{lem:weil-bound}, we obtain
$$\big|\sum\limits_{x\in \mathbb{F}_p}\psi(f_{\beta}(x))\big|\leq (e-1)\sqrt{p}.$$
Therefore,
\begin{align*}\label{eq5}
&~~~~\big|3^r\sum_{x\in \mathbb{F}_p }\mathbf{Z}(x-J_{\alpha})-(p+u_3)\big|\\
&\leq\sqrt{p}\sum_{e=3}^r\binom{r}{e}4^e(e-1)\\
&=\sqrt{p}\left(\sum_{e=1}^r\binom{r}{e}4^e(e-1)-\binom{r}{2} 4^2\right)\\
&=u_1\\
&=\sqrt{p}\big((4r-5)5^{r-1}-8r(r-1)+1\big),
\end{align*}
where the last equality follows from the proof of Lemma 3.5 in \cite{shi}.
Consequently, we have
\begin{align*}
\frac{1}{3^r}(p+u_3-u_1)
\leq\sum_{x\in \mathbb{F}_p}\mathbf{Z}(x-J_{\alpha})\leq
\frac{1}{3^r}(p+u_3 +u_1).
\end{align*}
Substituting the above estimates
into Lemma \ref{lem4}, we obtain
\begin{equation}\label{neq1-wtcode}
-\frac{1}{2\cdot 3^r}(p+u_3+u_1)
\leq w(c_{\alpha})-r-\frac{p}{2}+\sum\limits_{x\in J_{\alpha}}\mathbf{Z}(x-J_{\alpha})\leq
-\frac{1}{2\cdot 3^r}(p+u_3-u_1).
\end{equation}
Combining Eq.(\ref{neq1}) with Eq.(\ref{neq1-wtcode}), the desired result follows directly. This completes the proof. $\hfill\Box$

\begin{remark}
The results of Theorem \ref{result:thm1} can be generalized to the case of $N$-th residue codes.
\end{remark}

%
%
%

\textbf{Proof of Theorem \ref{result:thm3}.}
By Lemma \ref{lem9}, for any $u,v\in J_{\alpha}$, we have $h_{uv}\in\{-2+\frac{-s-9t}{2}, -2+\frac{-s+9t}{2}, s-2\}$,
where $s$, $t$ are as given in Lemma \ref{cyclotomic numbers}.

When $t>0$, we consider the following three cases.

$(i)$ If $s\geq 3t$, then $-2+\frac{-s+9t}{2}\leq s-2$. Hence, we have $$-2+\frac{-s-9t}{2}\leq h_{uv}\leq s-2.$$

$(ii)$ If $s\leq -3t$, then $-2+\frac{-s-9t}{2}\geq s-2$. Hence, we have
$$s-2\leq  h_{uv}\leq -2+\frac{-s+9t}{2}.$$

$(iii)$ If $-3t<s<3t$, then $$-2+\frac{-s-9t}{2}\leq h_{uv}\leq -2+\frac{-s+9t}{2}.$$

The case $t\leq0$ is similar. Substituting the bounds for $h_{uv}$ obtained in cases $(i)$--$(iii)$  into Eq.\eqref{u2}, we obtain the desired result.
$\hfill\Box$

\subsection{Proofs on the minimum distance of the code CP}\label{subsection 4.2}
In this subsection, we prove Theorem \ref{thm6} and present the lemmas required for its proof.

\begin{lemma}\cite{shi}\label{lem6}
Let $p$ be an odd prime with $p\equiv 1\pmod{3}$ and $F_p^*=\langle\lambda\rangle$. Let $H_k=\lambda^{k-1}\langle\lambda^3\rangle$, $q_{k-1}(x)=\sum\limits_{i\in H_k}x^i$ and $j(x)=\sum\limits_{i\in\mathbb{Z}_p}x^i=\frac{x^p-1}{x-1}$, where $k\in\{1,2,3\}$. If $2\notin H_1$, then
\begin{align*}
q_0(x)^6=q_v(x)+q_u(x),~q_0(x)^7=1+\frac{x^p-1}{x-1}\pmod{x^p-1},
\end{align*}
where $u,v\in\{0,1,2\}$, and $u\neq v$.
\end{lemma}

We now give an equivalent statement and a new proof of Lemma \ref{lem6} from the perspective of association schemes.

\begin{lemma}\label{adj-ma}
Let $p$ be an odd prime with $p\equiv 1\pmod 3$,  let $a,b,c,s,t$ be as presented in Lemma \ref{cyclotomic numbers}, and let $A_i~(0\leq i\leq 3)$ be the adjacency matrices of cubic cyclotomic association scheme. If we consider $A_i$ as matrices over $\mathbb{F}_2$, then
\par $(i)$ if $s$ is even, then $t$ is also even, and
$$A_i^2=A_i,~A_iA_j=0,~i\not=j,~1\leq i,j\leq 3;$$
\par  $(ii)$ if $s$ is odd,  then $t$ is also odd, and
$$A_1^6=A_1+bA_2+cA_3,~A_1^7=A_1+A_2+A_3=J-I.$$

\end{lemma}
\begin{proof}
Notice that $p_{ij}^{0}=0$ or $\frac{p-1}{3}$ for $1\leq i,j\leq 3$. If $i=j$, then
$$A_1^2=\sum\limits_{k=0}^{3}p_{11}^kA_k=\sum\limits_{k=1}^{3}(1-k,1-k)A_k=aA_1+bA_2+cA_3$$
by Condition $(iv^\prime)$ in Definition \ref{jhfa} and Eq.\eqref{eq2.3}. Similarly, we obtain
$$A_2^2=\sum\limits_{k=0}^{3}p_{22}^kA_k=cA_1+aA_2+bA_3$$ and
$$ A_3^2=\sum\limits_{k=0}^{3}p_{33}^kA_k=bA_1+cA_2+aA_3.$$
If $i\neq j$, then we obtain
$$A_1A_2=\sum\limits_{k=0}^{3}p_{12}^kA_k=bA_1+cA_2+(a+1)A_3,$$ $$A_1A_3=\sum\limits_{k=0}^{3}p_{13}^kA_k=cA_1+(a+1)A_2+bA_3$$
and
$$A_2A_3=\sum\limits_{k=0}^{3}p_{23}^kA_k=(a+1)A_1+bA_2+cA_3.$$

Next, regarding the cubic cyclotomic numbers $a, b, c$ as elements of $\mathbb{F}_2$, we determine their values by considering the following two cases according to the parity of $s$.

$(i)$ If $s$ is even, then $t$ is also even, and $p$ can be written as  $$p=(\frac{s}{2})^2 +27(\frac{t}{2})^2=s_0^2+27t_0^2,$$ where $s_0=\frac{s}{2}$ and $t_0=\frac{t}{2}$ with $s_0 \equiv 2 \pmod 3$, $(s_0+t_0) \equiv 1 \pmod{2}$.
Thus, $s+t \equiv 2\pmod 4$. It follows that $a$ is odd, $b$ and $c$ are even. Equivalently, $a=1$ and $b=c=0$. Therefore, the desired result follows.

$(ii)$ If $s$ is odd, then $t$ is also odd. Moreover, $p$ can be written as
$$p= s_0^2 +s_0+ 27(t_0^2+t_0)+7,$$ where $s_0=\frac{s-1}{2}$ and $t_0=\frac{t-1}{2}$ with $s_0 \equiv 0 \pmod 3$. It follows that $a=0$ and $b+c=1$.
Hence,
\begin{align*}
&A_1^2=bA_2+cA_3,~~~~~~~~~A_1^3=A_1+cA_2+bA_3,\\
&A_1^6=A_1+bA_2+cA_3,~~ A_1^7=A_1+A_2+A_3=J-I.
\end{align*}
This completes the proof.
\end{proof}

%
%
%
%

To prove Theorem \ref{thm6}, we need the following facts derived from Lemma \ref{adj-ma}.

{\bf Case $(i)$}: If $s$ and $t$ are even,  it follows from Lemma \ref{adj-ma} that
\begin{equation*}\label{or1}
A_i^2=A_i,~A_iA_j=0,~i\not=j,~1\leq i,~j\leq 3,
\end{equation*}
and
\begin{equation*}\label{or2}
J^2=J,~JA_i=A_iJ=0,~I=J+A_1+A_2+A_3,
\end{equation*}
which means that  we can decompose the $p$-dimensional vector space over $\mathbb{F}_2$ as the direct sum
\begin{equation}\label{V:sum}
\mathbb{F}_2^{p} = V_0 \oplus V_1 \oplus V_2 \oplus V_3,
\end{equation}
where $V_0, V_1, V_2, V_3$ denote the subspaces spanned by the row vectors of $J, A_1, A_2$, $A_3$, respectively.

By the argument above, we have the following lemma.
\begin{lemma}\label{CP:direct sum decompose}
Let  $p$ be an odd prime with $p\equiv 1\pmod{3}$ and
$p = s_0^2 + 27t_0^2$, where $s_0 \equiv 2\pmod{3}$.
Let $V_i~(0\leq i\leq 3)$ be defined by Eq.\eqref{V:sum}. Then the double circulant cubic residue codes
\begin{equation}\label{W:sum}
CP=W_0 \oplus W_1 \oplus W_2 \oplus W_3,
\end{equation}
where $$W_1=\{(\alpha,\alpha)\mid \alpha\in V_1\},~W_i=\{(\alpha,0)\mid \alpha\in V_i\}~\text{for}~i=0,2,3.$$
\end{lemma}

\begin{proof}
Clearly, we have
$$J(I_p,A_1)=(J,0),~A_i(I_p,A_1)=\left\{\begin{array}{ll}
(A_1,A_1),&i=1,\cr (A_i,0),&i=2,3.
\end{array}
\right.$$
Moreover, the subspaces spanned by the row vectors of these matrices are all subspaces of linear code $CP$.
Denote these subspaces by $W_0, W_1,W_2,W_3$, respectively. Then, by Eq.(\ref{V:sum}), we obtain
Eq.(\ref{W:sum}).
\end{proof}

{\bf Case $(ii)$}: If $s$ and $t$ are odd, it follows from Lemma \ref{adj-ma} that
\begin{equation*}\label{or3}
A_1^7=J-I,~JA_1=A_1J=0
\end{equation*}
and $$rank(A_1)=rank(A_1^7)=p-1.$$
Therefore, we can decompose the $p$-dimensional vector space over $\mathbb{F}_2$ as the direct sum
\begin{equation*}\label{V:oddsum}
\mathbb{F}_2^{p} = V_0 \oplus V_1,
\end{equation*}
where $V_0, V_1$ denote the subspaces spanned by the row vectors of $J, A_1$, respectively.

Similarly, by the argument above, we have the following lemma.
\begin{lemma}\label{CP:odd direct sum decompose}
Let $p$ be an odd prime with $p\equiv 1\pmod{3}$ and
$p = s_0^2+s_0 + 27(t_0^2+t_0)+7$, where $s_0\equiv 0 \pmod{3}$.
Let $V_i~(0\leq i\leq 1)$ be the same as above. Then the double circulant cubic residue codes
\begin{equation*}\label{W:odd sum}
CP=W_0 \oplus W_1,
\end{equation*}
where $$W_0=\{(\alpha,0)\mid \alpha\in V_0\},~ W_1=\{(\alpha,\alpha A_1)\mid \alpha\in V_1\}.$$
\end{lemma}

%

By applying Lemmas \ref{adj-ma}--\ref{CP:odd direct sum decompose}, we obtain Theorem \ref{thm6}.

\textbf{Proof of Theorem \ref{thm6}.}
$(i)$ Recall that the adjacency matrix $A_i$ of cubic cyclotomic association scheme is the matrix of degree $p$ whose rows and
columns are indexed by the elements of $\mathbb{F}_p$ arranged in their natural order $(0,1,2,\ldots,p-1)$ and whose $(x, y)$ entry
$$
(A_i)_{xy}=
\begin{cases}
1,&\text{if}~y-x\in H_i,\\
0,&\text{otherwise}.
\end{cases}
$$
Arrange the elements of $\mathbb{F}_p$ in the order of
$$0,\lambda,2\lambda,\ldots,(p-1)\lambda$$
and index the rows and columns of the matrix $M$, whose $(x, y)$ entry
$$
M_{xy}=
\begin{cases}
1,&\text{if}~y-x\in H_2,\\
0,&\text{otherwise}.
\end{cases}
$$
Clearly, $M=A_1$ and $M$ is obtained by permuting the rows and columns of $A_2$. Therefore, $C_2$ is equivalent to $C_1$. Similarly, $C_3$ is equivalent to $C_1$.

For $(ii)$, the result follows from Lemma \ref{CP:direct sum decompose}. For $(iii)$, the proof is obvious. This completes the proof.
$\hfill\Box$

\section{Conclusion}


In this paper, by analyzing the case where a vector has weight 2, we obtain a tighter bound, which not only improves upon the bound obtained by Shi et al. but also shows that their bound is trivial in most cases. Using association scheme theory, we simplify and reprove a theorem of Shi et al. and establish the equivalence of three classes of cubic residue cyclic codes without imposing additional conditions on the prime $p$. Furthermore, we derive a new upper bound on the minimum distance of these codes and present the equivalence of three classes of cubic residue cyclic codes by employing the theory of association schemes without extra restrictions
on prime p. We also provide the matrix representation of the idempotents of these codes and propose a conjecture on the minimum distance.




{}

\end{document}